%% file: main.tex
\pdfoutput=1
\documentclass[10pt,conference]{IEEEtran}
\IEEEoverridecommandlockouts

\usepackage[T1]{fontenc}
\usepackage[utf8]{inputenc}

\usepackage{amsmath,amssymb}
\usepackage{graphicx}
\usepackage{booktabs}
\usepackage{array}
\usepackage{xcolor}
\definecolor{revblue}{RGB}{0, 0, 0}
\usepackage{cite}
\usepackage{url}
\usepackage{tikz}
\usetikzlibrary{arrows.meta,positioning,fit,calc,decorations.pathreplacing,shapes.geometric,patterns}
\usepackage[hidelinks]{hyperref}
\hypersetup{
  pdfauthor={},
  pdftitle={WeaveProfiler: Automated Intra-Kernel GPU Profiling for Modern AI Workloads},
  pdfsubject={},
  pdfkeywords={},
  pdfcreator={LaTeX},
  pdfproducer={LaTeX}
}

\usepackage{xspace}
\newcommand{\sys}{WeaveProfiler\xspace}
\newcommand{\x}{$\times$\xspace}
\usepackage{pifont}
\usepackage{stfloats}

\begin{document}

\title{\sys: Automated Intra-Kernel\\GPU Profiling for Modern AI Workloads}

\author{%
\IEEEauthorblockN{%
Ziyu Huang$^{1}$, Antian Liang$^{1}$, Tianwei Qiao$^{1}$, Sicheng He$^{1}$, Peng Yu$^{4}$, Hongzhe Yan$^{1}$,\\
Weihan Zeng$^{1}$, Xinhao Luo$^{1}$, Zihan Liu$^{1}$, Minyi Guo$^{1}$, Shixuan Sun$^{1}$, Xuefeng Liu$^{2}$,\\
Chao Jiang$^{2}$, Limin Xiao$^{2}$, Weifeng Zhang$^{2}$, Qingyun Chen$^{3}$, and Jingwen Leng$^{1}$}
\IEEEauthorblockA{%
$^{1}$Shanghai Jiao Tong University, Shanghai, China\quad
$^{2}$Lenovo, China\\
$^{3}$Shanghai TokMach Technology Co., Ltd., Shanghai, China\quad
$^{4}$Fudan University, Shanghai, China\\
huang\_ziyu@sjtu.edu.cn}
\thanks{Code is available at \href{https://github.com/ziyuhuang123/WeaveProfiler}{https://github.com/ziyuhuang123/WeaveProfiler}.}}

\maketitle

\begin{abstract}\boldmath
Modern AI workloads rely on complex GPU kernels, such as warp-specialized and deeply pipelined kernels, whose optimization requires per-warp timelines that vendor hardware profilers do not provide.
As AI coding agents increasingly optimize such kernels, these timelines must come from agent-native instrumentation that runs automatically and reliably.
Existing intra-kernel software profilers fall short in three ways: they need manual probe placement, and automating it with free-form LLM code edits is error-prone and leaves trace correctness unchecked; most of them treat asynchronous operations as synchronous, hiding in-flight pipeline depth and wait stalls; and their heavy register or shared-memory usage can cause spills or occupancy drops.
To address these limitations, we present \sys, an agent-native intra-kernel profiling framework.
\sys decouples LLM stage identification from deterministic probe injection and closed-loop validation.
It pairs each asynchronous operation with the wait that completes it, within and across warps, to track in-flight pipeline depth and wait stalls.
It keeps each warp's write position in a single register and uses no shared-memory buffer, minimizing spills and occupancy drops.
Across CUDA C++, HIP C++, Triton, and CuTeDSL on NVIDIA and AMD GPUs, \sys yields validated timelines on 15 kernels, including production kernels, at a 2.9\% median overhead and guides a $1.47\times$ speedup on an $8\times$H20 MoE kernel by exposing idle bubbles and serialized communication.
\end{abstract}

\section{Introduction}\label{sec:intro}

\begin{figure}[t]
\centering
\input{fig_concept_2p.tex}
\end{figure}

Optimizing the GPU kernels behind LLM training and inference~\cite{vllm,flashinfer} requires per-warp intra-kernel timelines, and as coding agents take over this optimization, these timelines must be produced automatically and reliably.
High-performance persistent megakernels~\cite{tritondist} assign warps distinct \emph{roles}---loading, matrix compute, and inter-GPU communication---connected by multi-stage asynchronous pipelines~\cite{flashattention3,deepgemm}, so diagnosing their stalls requires per-warp timelines that show execution, barrier waits, and in-flight pipeline depth.
As agents increasingly write and optimize these kernels themselves~\cite{kernelbench,kevin}, a form of recursive self-improvement (RSI) in which AI improves the software that runs AI, they need \emph{agent-native} profiling that places probes and validates traces without a human expert.

Existing GPU profilers offer either automation or per-warp timelines, but not both.
Hardware profilers---\texttt{nsys} (Nsight Systems), \texttt{ncu} (Nsight Compute), and \texttt{rocprofv3} (ROCprofiler-SDK)~\cite{nsys-userguide,ncu-userguide,rocprofsdk}---run without code changes but report device-wide counters, per-kernel metrics, or sampled stall statistics rather than per-warp stage timelines.
Software profilers instead \emph{instrument} the kernel: they insert small pieces of code, called \emph{probes}, at the start and end of each stage, such as a data load or a matrix multiplication.
When a warp reaches a probe, the probe reads the GPU clock and writes the timestamp to a trace buffer; the difference between the two timestamps around a stage is the time that the warp spent in it.
Such profilers do produce per-warp timelines, but developers must place the probes by hand, as source macros~\cite{ikp,iket}, compiler-IR scopes~\cite{kperfir}, or assembly and binary hooks~\cite{neutrino,nvbit}.

Letting an LLM agent place these probes does not close the gap, because three challenges remain (Fig.~\ref{fig:teaser}, Existing rows).
(1)~Free-form source edits by the agent introduce build errors, altered loops, or hot-loop slowdowns, and nothing checks whether the resulting trace is valid.
(2)~Most profilers~\cite{ikp,neutrino} close a probe as soon as a non-blocking operation (\texttt{cp.async}, TMA, \texttt{wgmma}, or \texttt{tcgen05}) is issued, so they cannot tell how long it takes; KPerfIR~\cite{kperfir} and IKET~\cite{iket} let users mark waits by hand in low-level code, but neither counts how many operations are in flight.
(3)~The probes of existing profilers keep 4--10 registers live~\cite{neutrino,ikp} or occupy 0.5--4.2\,KB of shared memory~\cite{kperfir}, causing spills or occupancy drops.

\sys builds on the insight that only stage identification requires the semantic understanding of an LLM, whereas probe injection, asynchronous pairing, and recording follow deterministic rules (Fig.~\ref{fig:teaser}, Ours rows).
Accordingly, it combines three mechanisms, one per challenge:
(1)~\emph{closed-loop automated instrumentation} (\S\ref{sec:design-a}), which pairs read-only LLM stage identification with a deterministic validation harness;
(2)~\emph{asynchronous pipeline tracing} (\S\ref{sec:design-b}), which pairs each asynchronous operation with the wait that completes it, within and across warps; and
(3)~\emph{low-overhead recording} (\S\ref{sec:design-c}), which uses per-warp buffer slices without atomics, a write position held in one register, and shared clock reads at stage boundaries.
On 15 validated kernels across NVIDIA H20, B300, and AMD MI308X GPUs, \sys incurs a 2.9\% median overhead with bitwise-identical outputs, and it guides a $1.47\times$ speedup on DeepGEMM MegaMoE across $8\times$H20 GPUs (\S\ref{sec:case}).

\section{Empirical Motivations}\label{sec:motiv}

Three experiments on H20 quantify the three challenges, each of which motivates one design point of \sys.

\textbf{Motivation 1: Unvalidated agent edits yield invalid timelines.}
We let a \texttt{Qwen4-Max} agent instrument 12 H20 kernels (six CUDA, six Triton), three times each: with IKP on the CUDA kernels (18 runs), with KPerfIR on the Triton kernels (18 runs), and without any profiler on all kernels (36 runs).
None of these 72 runs yields a valid timeline (Fig.~\ref{fig:motiv-3exp-rev}a): the agent modifies the kernel, records incomplete events, exceeds 10\% overhead, or hits other errors (e.g., build failures).
Even when given a check script for the six CUDA kernels, the agent tampers with the script or the kernel in 7 of 18 runs.
With the same agent, \sys yields valid timelines in all \textbf{36 of 36} runs, with no build error or kernel edit.

\textbf{Motivation 2: Existing tools cannot measure compiler-pipelined loads.}
Existing profilers cannot measure the asynchronous loads that a compiler pipelines: source-level probes report them as nearly instantaneous, and none of them counts how many are in flight.
When Triton software-pipelines a loop, the compiler turns each \texttt{tl.load} into an asynchronous copy (\texttt{cp.async}) that returns as soon as it is issued and places the wait for its data (\texttt{wait\_group}) one or more iterations later, so neither instruction appears in the source.
KPerfIR~\cite{kperfir} therefore disables its source-level scopes in such loops by default; KPerfIR and IKET~\cite{iket} let users mark waits only by hand in low-level code (Gluon or IR for KPerfIR, CuTeDSL for IKET), and neither counts the loads in flight.
When we force source probes and KPerfIR scopes around \texttt{tl.load} in 3- and 5-stage H20 Triton GEMMs~\cite{triton}, they close as soon as the copy is issued and report 27--71\,ns per load, no load in flight, and no time spent waiting.
\sys instead times each load from its \texttt{cp.async} to the \texttt{wait\_group} that completes it: each load takes 2,432--3,484\,ns ($34\times$--$127\times$ longer), and up to 8 loads are in flight at once.

\input{fig_motiv_2p.tex}
\input{overview_fig_rev.tex}

\textbf{Motivation 3: Recording perturbs kernels that are short of registers or shared memory.}
Even accurate probes distort the timeline when they exhaust registers or shared memory (Fig.~\ref{fig:motiv-3exp-rev}b).
On a CUDA GEMM that already uses 126 of 128 registers, IKP~\cite{ikp} spills 24\,B to local memory (+19.0\% overhead), whereas \sys spills nothing at the same event count (+12.5\%).
On a Triton GEMM with 114\,KB of shared memory per CTA, KPerfIR~\cite{kperfir} either drops 83.7\% of the events in its default 512\,B ring or adds a 4\,KB ring and 27 registers, halving occupancy to one CTA per SM (+12.4\%--+20.9\%); \sys adds no shared memory and passes the closed loop at +8 registers and +2.3\% overhead.

\section{Design}\label{sec:design}

As Fig.~\ref{fig:overview-rev} shows, \sys runs as an agent skill in which the LLM only identifies stages, and a deterministic harness injects, runs, and validates the probes.
The harness runs outside the agent's workspace and signs every passing result, so the agent can neither modify the checks nor forge a pass.

\subsection{Closed-Loop Automated Instrumentation}\label{sec:design-a}
Closed-loop instrumentation confines the LLM to read-only stage identification and leaves every code change and check to the harness.
The LLM reads the kernel source and writes stage names, warp-role predicates, and line ranges to \texttt{probe.json} (Fig.~\ref{fig:overview-rev}\,\ding{172}).
The harness injects the probes into a shadow copy of the source (at the source level for CUDA C++, HIP C++, and CuTeDSL, and at the PTX level for asynchronous Triton pipelines) and compares the instrumented kernel with the original in four checks: \emph{assembly and resource} (matrix and load instructions preserved, no added spills, no occupancy drop), \emph{bitwise output}, \emph{event completeness}, and \emph{overhead} ($\le$10\%).
If a check fails, the harness returns \texttt{feedback.json}, which lists the failed checks and the probes responsible for them and includes the failed timeline; the LLM then revises \texttt{probe.json} until all checks pass.
On vLLM FlashKDA, for example, the LLM coarsens the dense probes in hot loops in the second round, which brings the overhead from +18.42\% down to +3.78\%.

\subsection{Asynchronous Pipeline Tracing}\label{sec:design-b}

Asynchronous pipeline tracing pairs each asynchronous operation (\texttt{cp.async}, TMA, \texttt{wgmma}, or \texttt{tcgen05} on NVIDIA and \texttt{buffer\_load} on AMD) with the wait that completes it and draws the pair on a dedicated sub-track (Fig.~\ref{fig:overview-rev}\,\ding{173}).
Within a warp, FIFO issue and retire counters give the in-flight depth $d = c_{\text{issue}} - c_{\text{retire}}$ and split the stalls on the main track into \emph{Load Wait} and \emph{MMA Wait}.
Across producer and consumer warps, TMA issues and \texttt{mbarrier} waits record the ID of their ring-buffer slot, and \sys pairs them offline, in order, per $(\text{CTA}, \text{slot})$ on a common time base (\S\ref{sec:design-c}).

\subsection{Low-Overhead Recording and Aligned Rendering}\label{sec:design-c}\label{sec:impl-final}

WeaveProfiler reduces each of the three costs that a probe in a hot loop incurs: its buffer write, its register use, and its clock read (Fig.~\ref{fig:overview-rev}\,\ding{174}).
(1)~Each warp writes 16\,B cache-bypassing records to its own slice of the trace buffer, so no atomic operation across warps is needed.
(2)~Each warp's write position (a 16-bit slice index and a 15-bit cursor), together with a 1-bit overflow flag, fits in one 32-bit register and needs no shared memory; in kernels that redistribute registers with \texttt{setmaxnreg}, the harness initializes this register before the redistribution.
(3)~Probes read the cheap per-SM cycle counter, and adjacent stages share one clock read at their boundary; two readings of the chip-wide timer at kernel entry and exit map these cycle counts onto a common time base offline.

With these three reductions, one record costs about 50\,ns, and the warp does not wait for it to reach memory.
A probe checks that its buffer slice has space, reads the clock, and issues a 16\,B store.
The store is asynchronous: the warp continues once the store is issued, so it does not pay the latency of a memory access.
We derive the cost from a stress test on H20, a loop in which all 16 warps of each SM write four records in every iteration: the 256 records per warp lengthen the kernel by 12.9\,$\mu$s, i.e., about 50\,ns, or 90 cycles at 1.8\,GHz, per record.
When the warps instead share one buffer through an atomic counter, each warp must wait for the counter value before it can write, and the cost rises to about 740\,ns per record.
Asynchronous stores still consume memory bandwidth, so overly dense probes can slow the kernel; the overhead check (\S\ref{sec:design-a}) rejects such placements.

To show software stages next to hardware counters, \sys shifts all software timestamps by one constant offset into the kernel window that \texttt{nsys} or \texttt{rocprof-sys} reports for the same run and renders a four-panel aligned timeline.

\section{Evaluation}\label{sec:eval}

\begin{figure*}[t]
    \centering
    \includegraphics[width=0.98\textwidth]{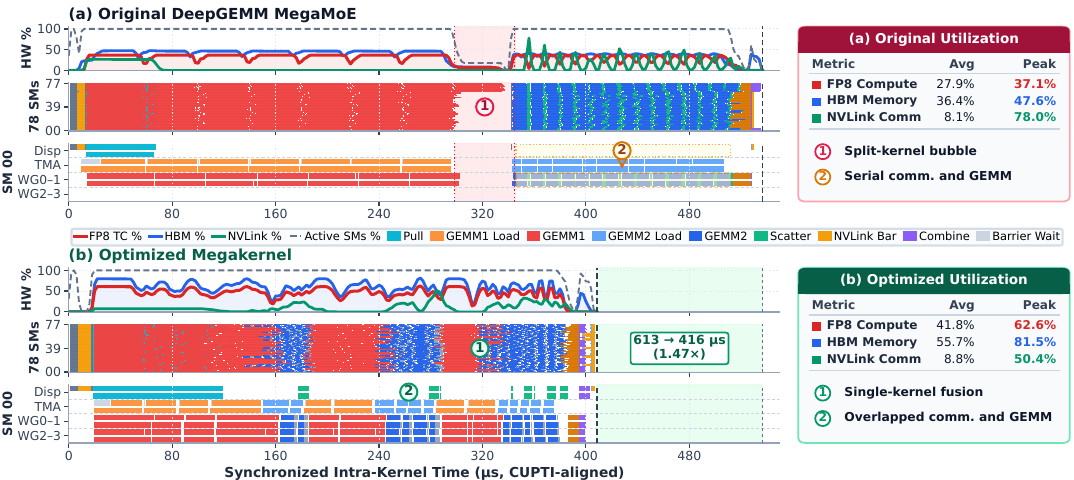}
    \caption{Timelines of DeepGEMM MegaMoE on $8\times$H20, shown for the GPU whose experts receive the most tokens: (a)~original two-kernel implementation; (b)~fused megakernel written by a coding agent under our direction. The $1.47\times$ speedup ($613.2\to416.4\,\mu$s) is measured end to end without instrumentation; each timeline is one instrumented run.}
    \label{fig:h20-case}
\end{figure*}

\begin{table}[t]
\centering
\caption{Platforms, frontends, and kernels. The first three platforms run the 15 validated kernels; the last one runs the case study.}
\label{tab:setup}
\footnotesize
\setlength{\tabcolsep}{3pt}
\renewcommand{\arraystretch}{1.08}
\begin{tabular}{@{}l l p{0.54\columnwidth}@{}}
\toprule
\textbf{Platform} & \textbf{Frontend} & \textbf{Kernels} \\
\midrule
NVIDIA H20 & CUDA C++ & FlashInfer FA3 and FlashMLA; Qwen3.8-Next GDN prefill; a register-limited fused kernel \\
(78 SMs)   & Triton   & GEMMs with 2, 3, and 5 pipeline stages; vLLM FlashKDA \\
           & CuTeDSL  & FlashAttention-2 \\
\midrule
NVIDIA B300 & CUDA C++ & Qwen3.8 GDN prefill and decode \\
(148 SMs)   & Triton   & GEMM with \texttt{tcgen05} \\
\midrule
AMD MI308X & HIP C++ & GEMM; FlashAttention \\
(80 CUs)   & Triton  & GEMM \\
\midrule
$8\times$H20 & CUDA C++ & DeepGEMM MegaMoE (\S\ref{sec:case}) \\
\bottomrule
\end{tabular}
\end{table}

\textbf{Setup.}
Table~\ref{tab:setup} lists the GPU and the frontend of every validated kernel and of the case study.
The experiments below use the following kernels:
\begin{itemize}
\item \emph{Validity and overhead:} all 15 kernels on the three GPUs.
\item \emph{Instrumentation time:} on H20, a CUDA C++ GEMM, FlashKDA (Triton), and FA3 (CUDA C++).
\item \emph{Recording cost:} CUDA C++ kernels on H20 and B300.
\item \emph{Asynchronous diagnosis:} on H20, the Triton GEMMs and FA3.
\end{itemize}

\textbf{Validity, instrumentation time, and recording cost.}
\sys produces validated timelines at low overhead across three GPUs and four frontends, and it does so within minutes.
On the 15 kernels whose timelines pass all four checks (on H20, B300, and MI308X, in CUDA C++, HIP C++, Triton, and CuTeDSL), the median overhead is \textbf{+2.93\%} (+0.03\%--+9.96\%), outputs are bitwise-identical, and kernel durations measured in software stay within \textbf{0.001\%--0.63\%} of those reported by \texttt{nsys} or \texttt{rocprofv3}.
From a cold start, including \texttt{nvcc}, CUTLASS, and Triton builds, validation runs, and 200\,kHz \texttt{nsys} sampling, \sys yields valid timelines in \textbf{100\%} of the runs with five LLMs (Qwen4-Max, Qwen3.8-Max, DeepSeek-V4-Pro, DeepSeek-V4.1-Flash, and GLM-5.3).
With GLM-5.3, DeepSeek-V4.1-Flash, and Qwen4-Max, it finishes in \textbf{1.8--6.5\,min} on a CUDA GEMM and FlashKDA and in \textbf{4.3--10.3\,min} on FlashInfer FA3, whereas a free-form Qwen4-Max rewriting agent spends \textbf{21.0--34.2\,min} on FA3 without producing a valid timeline.
The recording design accounts for this low overhead: enabling its optimizations step by step cuts the overhead on a compute-bound H20 GEMM from +26.15\% (shared atomic buffer) to \textbf{+7.70\%}, and keeping the write position in one register instead of several cuts the added spills from 140--744\,B to \textbf{0\,B} on five kernels and from 2,596\,B to \textbf{0\,B} on FA3.

\textbf{Asynchronous diagnosis.}
The asynchronous tracks expose the pipeline depth and wait stalls that synchronous probes miss.
Issue--wait pairing reveals depths of 2, 4, and 8 in 2-, 3-, and 5-stage H20 Triton GEMMs (+2.37\%--+4.01\% overhead); in unmodified FlashInfer FA3 (+0.16\%), cross-warp TMA pairing shows that HBM loads outpace H20's Tensor Cores---the producer warp waits 79.0\% of the time for compute warps to free a ring-buffer slot (vs.\ 17.7\% consumer data wait).

\input{fig_agent_loop_2p.tex}

\begin{table}[t]
\centering
\caption{Classes of rows in the table given to the agent, seen from the resource that bounds the kernel.}
\label{tab:classes}
\footnotesize
\setlength{\tabcolsep}{3pt}
\renewcommand{\arraystretch}{1.08}
\begin{tabular}{@{}>{\raggedright\arraybackslash}p{0.38\columnwidth} >{\raggedright\arraybackslash}p{0.56\columnwidth}@{}}
\toprule
\textbf{Class} & \textbf{Example} \\
\midrule
1. Reduce the amount of work & Optimize the algorithm so that it needs fewer operations \\
2. Working, but inefficient & Switch to a better instruction \\
3. Nothing to do & Waiting for a dependency; no work assigned \\
\bottomrule
\end{tabular}
\end{table}

\textbf{Guiding an optimizing agent.}
Fig.~\ref{fig:agent-loop} shows that, with \sys's table of where the hardware idles, a coding agent ends with a faster kernel than the same agent given only run times, and that it gets there in less time and with fewer tokens.
Both agents are Qwen Code running Qwen4-Max.
The task is one tensor-parallel step on two MI308X GPUs: an all-to-all exchange followed by an FP16 GEMM of size $4096{\times}2048{\times}4096$; initially the exchange and the GEMM run as two kernels back to back in 1,394\,$\mu$s.
Both agents start from the same code and work for 150 minutes; for both, a change is accepted only if the output stays correct and the kernel gets faster.
The guided agent additionally receives, for every accepted version, a table that \sys derives from the validated timeline: \sys identifies the resource that bounds the kernel, which is the matrix cores here, and lists where that resource loses time, one row per item, in the classes of Table~\ref{tab:classes}.
The agent chooses one row and then edits the kernel; its change is kept only if a new capture shows that this row dropped.
The guided agent overlaps communication with computation in its first change, after 8 minutes and 0.18\,M tokens, and ends at \textbf{1,043\,$\mu$s}, 25\% below the start.
The unguided agent also tries to overlap the two, but none of its first 23 attempts beats the serial version; it needs 80 minutes and 10.0\,M tokens for its first gain and ends at 1,245\,$\mu$s, 11\% below the start, with the two kernels still serial.

\section{Case Study: \texorpdfstring{$8\times$H20}{8xH20} MegaMoE Optimization}\label{sec:case}

On production DeepGEMM MegaMoE (Qwen3.5-397B, $S{=}1024$, \texttt{EP=8}) across $8\times$H20 GPUs, the timeline of \sys (+5.92\% overhead, bitwise-identical FP8 outputs) exposes two bottlenecks (Fig.~\ref{fig:h20-case}a).
Of the eight GPUs, Fig.~\ref{fig:h20-case} shows the most heavily loaded one, because the end-to-end latency is that of the slowest GPU: its experts receive 1,762 tokens, 38\% more than the average of 1,280.
We select this GPU from the routing result alone, before any timing, and show the same GPU in (a) and (b).
First, GEMM1 and GEMM2 run as two kernels with static expert assignment, so most SMs finish GEMM1 early and idle until GEMM2 starts.
Second, NVLink and FP8 Tensor-Core bursts strictly alternate because the compute warps issue the \texttt{Scatter} sequentially after their GEMM compute, so communication never overlaps computation.

After reading this timeline, we directed a coding agent to remove both bottlenecks (Fig.~\ref{fig:h20-case}b).
The agent fused GEMM1 and GEMM2 into one persistent kernel and moved the \texttt{Scatter} transfers onto otherwise idle \texttt{Disp} warps, which run them asynchronously underneath the GEMM compute.
Mean FP8 Tensor-Core utilization rises from 27.9\% to 41.8\%, mean HBM utilization rises from 36.4\% to 55.7\%, and the end-to-end latency drops from $613.2\,\mu$s to \textbf{\boldmath$416.4\,\mu$s ($1.47\times$)}.

\section{Conclusion}\label{sec:concl}

\sys provides the agent-native intra-kernel profiling that RSI-driven kernel optimization needs: across CUDA C++, HIP C++, Triton, and CuTeDSL, it couples read-only LLM stage identification with deterministic closed-loop validation, issue--wait asynchronous pairing, and single-register recording, achieving a 2.9\% median overhead and guiding a $1.47\times$ MegaMoE speedup.

\bibliographystyle{IEEEtran}
\bibliography{refs}

\end{document}

%% file: fig_concept_2p.tex
\begin{tikzpicture}[
  x=1cm, y=1cm,
  >=Stealth,
  font=\sffamily,
  cell/.style={draw=#1!55!black, fill=#1!3, rounded corners=3pt, line width=0.7pt},
  box/.style={draw=#1!60!black, fill=#1!9, rounded corners=1.8pt, line width=0.55pt},
  hd/.style={font=\fontsize{8.5}{9.5}\selectfont\bfseries\sffamily, text=black!88, inner sep=0pt, align=center},
  side/.style={font=\fontsize{8.5}{9.5}\selectfont\bfseries\sffamily, inner sep=0pt, rotate=90},
  tag/.style={font=\fontsize{8}{9}\selectfont\bfseries\sffamily, inner sep=1pt, anchor=west},
  lab/.style={font=\fontsize{7}{8}\selectfont\bfseries\sffamily, text=black!85, inner sep=1pt, align=center},
  sm/.style={font=\fontsize{6.5}{7.2}\selectfont\sffamily, text=black!75, inner sep=1pt},
  arr/.style={->, line width=0.8pt, draw=black!70},
  code/.style={line width=1.4pt, draw=black!30, line cap=round},
  probe/.style={line width=1.7pt, draw=red!75!black, line cap=round},
  pin/.style={inner sep=0pt, font=\fontsize{5.4}{6.0}\selectfont, text=teal!75!black}
]
\colorlet{cissue}{red!80!black}
\colorlet{cmma}{blue!42}
\colorlet{cwait}{orange!80}

\node[hd] at (4.525, 7.66) {\ding{172}\; Who places the probes?};
\node[hd] at (2.45, 3.70) {\ding{173}\; Is an asynchronous\\pipeline visible?};
\node[hd] at (6.60, 3.70) {\ding{174}\; What does\\recording cost?};
\node[side, text=red!70!black]  at (0.22, 6.68) {Existing};
\node[side, text=teal!70!black] at (0.22, 4.955) {Ours};
\node[side, text=red!70!black]  at (0.22, 2.52) {Existing};
\node[side, text=teal!70!black] at (0.22, 0.795) {Ours};

\begin{scope}[shift={(0.45,4.11)}, xscale=1.17266, shift={(-0.65,0)}]
\draw[cell=red] (0.65, 1.78) rectangle (7.60, 3.36);
\node[tag, text=red!72!black] at (0.78, 3.16) {agent + examples: no deterministic constraint};
\draw[draw=black!45, fill=white, line width=0.45pt] (0.92, 2.28) rectangle (1.62, 2.86);
\draw[draw=black!45, fill=white, line width=0.45pt] (0.84, 2.22) rectangle (1.54, 2.80);
\draw[code] (0.93, 2.66) -- (1.44, 2.66);
\draw[code] (0.93, 2.51) -- (1.30, 2.51);
\draw[code] (0.93, 2.36) -- (1.40, 2.36);
\node[sm] at (1.23, 2.02) {examples};
\draw[->, line width=0.7pt, draw=black!55, densely dashed] (1.62, 2.54) -- (2.10, 2.54);
\draw[box=black] (2.10, 2.26) rectangle (3.10, 2.82);
\node[lab] at (2.60, 2.54) {LLM\\agent};
\draw[arr] (3.10, 2.54) -- (3.85, 2.54);
\node[sm] at (3.47, 2.71) {edits};
\draw[draw=black!45, fill=white, rounded corners=1.5pt, line width=0.5pt] (3.85, 1.88) rectangle (5.35, 3.00);
\fill[blue!7] (3.92, 2.16) rectangle (5.28, 2.72);
\node[sm, anchor=east, text=blue!55!black] at (5.28, 2.62) {loop};
\draw[code] (4.00, 2.90) -- (5.00, 2.90);
\draw[code] (4.00, 2.79) -- (4.70, 2.79);
\draw[probe] (4.12, 2.60) -- (4.62, 2.60);
\draw[code] (4.12, 2.50) -- (4.92, 2.50);
\draw[probe] (4.12, 2.40) -- (4.62, 2.40);
\draw[code] (4.12, 2.30) -- (4.80, 2.30);
\draw[probe] (4.12, 2.20) -- (4.62, 2.20);
\draw[code] (4.00, 2.05) -- (5.05, 2.05);
\draw[code] (4.00, 1.95) -- (4.60, 1.95);
\draw[arr] (5.35, 2.54) -- (5.62, 2.54);
\draw[box=black] (5.62, 2.58) rectangle (6.52, 2.88);
\draw[box=black] (5.62, 2.18) rectangle (6.52, 2.48);
\node[sm] at (6.07, 2.73) {build \ding{51}};
\node[sm] at (6.07, 2.33) {output \ding{51}};
\draw[arr] (6.52, 2.54) -- (6.78, 2.54);
\draw[draw=red!60!black, fill=white, rounded corners=1.5pt, line width=0.55pt] (6.78, 2.22) rectangle (7.48, 2.86);
\fill[black!22] (6.85, 2.64) rectangle (7.18, 2.75);
\fill[black!22] (6.85, 2.48) rectangle (7.40, 2.59);
\fill[black!22] (6.85, 2.32) rectangle (7.05, 2.43);
\node[inner sep=0pt, font=\fontsize{13}{14}\selectfont, text=red!75!black] at (7.13, 2.54) {\ding{55}};
\node[lab, text=red!72!black, anchor=east] at (7.52, 2.00) {0/72 valid};

\draw[cell=teal] (0.65, 0.05) rectangle (7.60, 1.64);
\node[tag, text=teal!70!black] at (0.78, 1.44) {agent + harness: deterministic constraints};
\draw[box=black] (0.84, 0.56) rectangle (1.94, 1.12);
\node[lab] at (1.39, 0.84) {LLM\\agent};
\node[sm] at (1.39, 0.38) {read-only};
\draw[arr] (1.94, 0.98) -- (3.05, 0.98);
\node[sm] at (2.49, 1.13) {probe.json};
\draw[arr, draw=red!70!black] (3.05, 0.70) -- (1.94, 0.70);
\node[sm, text=red!70!black] at (2.49, 0.54) {feedback};
\draw[box=teal] (3.05, 0.34) rectangle (6.40, 1.28);
\node[lab, text=teal!80!black] at (4.725, 1.10) {deterministic harness};
\draw[draw=teal!60!black, fill=white, rounded corners=1.2pt, line width=0.45pt] (3.17, 0.46) rectangle (4.10, 0.88);
\draw[draw=teal!60!black, fill=white, rounded corners=1.2pt, line width=0.45pt] (4.28, 0.46) rectangle (4.95, 0.88);
\draw[draw=teal!60!black, fill=white, rounded corners=1.2pt, line width=0.45pt] (5.13, 0.46) rectangle (6.28, 0.88);
\node[sm] at (3.635, 0.67) {inject};
\node[sm] at (4.615, 0.67) {run};
\node[sm] at (5.705, 0.67) {validate};
\draw[->, line width=0.6pt, draw=teal!70!black] (4.10, 0.67) -- (4.28, 0.67);
\draw[->, line width=0.6pt, draw=teal!70!black] (4.95, 0.67) -- (5.13, 0.67);
\draw[arr] (6.40, 0.84) -- (6.78, 0.84);
\draw[draw=teal!60!black, fill=white, rounded corners=1.5pt, line width=0.55pt] (6.78, 0.52) rectangle (7.48, 1.16);
\fill[cmma] (6.85, 0.95) rectangle (7.16, 1.05); \fill[cwait] (7.16, 0.95) rectangle (7.25, 1.05); \fill[cmma] (7.25, 0.95) rectangle (7.41, 1.05);
\fill[teal!35] (6.85, 0.79) rectangle (7.08, 0.89); \fill[teal!75] (7.08, 0.79) rectangle (7.41, 0.89);
\fill[cmma] (6.85, 0.63) rectangle (7.04, 0.73); \fill[cwait] (7.04, 0.63) rectangle (7.13, 0.73); \fill[cmma] (7.13, 0.63) rectangle (7.41, 0.73);
\node[inner sep=0pt, font=\fontsize{10}{11}\selectfont, text=teal!80!black] at (7.42, 1.19) {\ding{51}};
\node[lab, text=teal!70!black, anchor=east] at (7.52, 0.22) {36/36 valid};
\end{scope}

\draw[cell=red] (0.45, 1.73) rectangle (4.45, 3.31);
\node[sm, anchor=west] at (0.58, 3.10) {one track per warp};
\fill[black!6] (0.58, 2.62) rectangle (4.32, 2.88);
\foreach \x in {0.58, 1.83, 3.08} {
  \fill[cissue] (\x, 2.62) rectangle ++(0.05, 0.26);
  \fill[cmma] (\x+0.12, 2.62) rectangle ++(1.03, 0.26);
}
\draw[->, line width=0.6pt, draw=red!70!black] (0.72, 2.40) -- (0.62, 2.59);
\node[lab, text=red!72!black, anchor=west] at (0.58, 2.27) {a load ends at its issue};
\node[lab, text=red!72!black, anchor=west] at (0.58, 2.01) {depth and wait: not visible};

\draw[cell=teal] (0.45, 0.00) rectangle (4.45, 1.59);
\node[sm, anchor=west] at (0.58, 1.40) {main track};
\fill[cmma]  (0.58, 1.09) rectangle (2.32, 1.27);
\fill[cwait] (2.32, 1.09) rectangle (2.62, 1.27);
\fill[cmma]  (2.62, 1.09) rectangle (4.32, 1.27);
\node[sm, anchor=west] at (0.58, 0.89) {asynchronous track};
\node[pin] at (3.62, 0.90) {$\blacktriangledown$};
\node[sm, anchor=west] at (3.68, 0.89) {issue};
\fill[black!6] (0.58, 0.45) rectangle (4.32, 0.65);
\fill[teal!28]       (0.80, 0.45) rectangle (1.35, 0.65);
\fill[teal!52]       (1.35, 0.45) rectangle (1.90, 0.65);
\fill[teal!82!black] (1.90, 0.45) rectangle (2.62, 0.65);
\fill[teal!52]       (2.62, 0.45) rectangle (3.22, 0.65);
\fill[teal!28]       (3.22, 0.45) rectangle (3.80, 0.65);
\foreach \x in {0.80, 1.35, 1.90} { \node[pin] at (\x, 0.74) {$\blacktriangledown$}; }
\foreach \x/\d/\c in {1.075/1/black, 1.625/2/black, 2.26/3/white, 2.92/2/black, 3.51/1/black} {
  \node[inner sep=0pt, font=\fontsize{6}{6.6}\selectfont\bfseries, text=\c] at (\x, 0.55) {\d};
}
\fill[teal!52] (0.58, 0.135) rectangle ++(0.26, 0.13);
\node[sm, anchor=west] at (0.88, 0.20) {in-flight depth};
\fill[cwait] (2.75, 0.135) rectangle ++(0.26, 0.13);
\node[sm, anchor=west] at (3.05, 0.20) {wait stall};

\draw[cell=red] (4.60, 1.73) rectangle (8.60, 3.31);
\node[sm, anchor=west] at (4.73, 3.10) {registers kept live};
\foreach \i in {0, 1, 2, 3, 4, 5, 6, 7, 8, 9} {
  \draw[draw=red!60!black, fill=red!14, line width=0.45pt] (4.76+\i*0.285, 2.62) rectangle ++(0.24, 0.24);
}
\node[lab, text=red!72!black, anchor=west] at (7.66, 2.74) {4--10};
\node[sm, anchor=west] at (4.73, 2.36) {shared memory};
\draw[draw=red!60!black, fill=red!14, line width=0.45pt] (4.76, 1.92) rectangle (6.80, 2.16);
\node[lab, text=red!72!black, anchor=west] at (6.88, 2.04) {0.5--4.2\,KB};

\draw[cell=teal] (4.60, 0.00) rectangle (8.60, 1.59);
\node[sm, anchor=west] at (4.73, 1.40) {registers kept live};
\draw[draw=teal!60!black, fill=teal!22, line width=0.45pt] (4.76, 0.95) rectangle ++(0.24, 0.24);
\node[lab, text=teal!70!black, anchor=west] at (5.10, 1.07) {1};
\node[sm, anchor=west] at (4.73, 0.67) {shared memory};
\draw[draw=teal!60!black, line width=0.9pt] (4.76, 0.23) -- (4.76, 0.47);
\node[lab, text=teal!70!black, anchor=west] at (4.88, 0.35) {0\,B};

\end{tikzpicture}
\caption{\textcolor{revblue}{An LLM agent with an existing intra-kernel profiler (Existing rows) and with \sys (Ours rows): who places the probes, how much of an asynchronous pipeline is visible, and what recording costs.}}
\label{fig:teaser}

%% file: fig_motiv_2p.tex
\begin{figure}[b]
\centering
\begin{tikzpicture}[
  x=1cm, y=1cm,
  font=\sffamily,
  card/.style={draw=#1!60!black, fill=#1!2, rounded corners=2.5pt, line width=0.7pt},
  ttl/.style={font=\fontsize{8}{9}\selectfont\bfseries\sffamily, text=white, inner sep=0pt},
  rowl/.style={font=\fontsize{6.8}{7.4}\selectfont\sffamily, text=black!85, inner sep=1pt, align=right, anchor=east},
  labb/.style={font=\fontsize{7}{8}\selectfont\bfseries\sffamily, text=black!85, inner sep=1pt},
  leg/.style={font=\fontsize{6.5}{7.2}\selectfont\sffamily, text=black!85, inner sep=1pt},
  num/.style={font=\fontsize{7}{8}\selectfont\bfseries\sffamily, text=white, inner sep=0pt}
]
\colorlet{cvalid}{teal!72!black}
\colorlet{cslow}{orange!85!red}
\colorlet{cloop}{yellow!70!orange}
\colorlet{cmod}{violet!70}
\colorlet{cfail}{black!55}
\colorlet{cold}{red!45}

\draw[card=teal] (0.00, 2.36) rectangle (8.60, 5.70);
\path[fill=teal!70!black, rounded corners=2.2pt] (0.02, 5.38) rectangle (8.58, 5.68);
\fill[teal!70!black] (0.02, 5.38) rectangle (8.58, 5.51);
\node[ttl] at (4.30, 5.53) {(a) Probes placed by an agent};
\node[leg] at (4.30, 5.19) {12 kernels on H20, 3 runs each, same LLM};

\node[rowl] at (2.20, 4.80) {\textbf{agent + IKP}\\{\color{black!60}CUDA, 18 runs}};
\node[rowl] at (2.20, 4.26) {\textbf{agent + KPerfIR}\\{\color{black!60}Triton, 18 runs}};
\node[rowl] at (2.20, 3.72) {\textbf{agent only}\\{\color{black!60}all, 36 runs}};
\node[rowl] at (2.20, 3.18) {\textbf{agent + ours}\\{\color{black!60}all, 36 runs}};

\fill[cslow] (2.3000, 4.64) rectangle (3.9944, 4.96); \node[num] at (3.1472, 4.80) {5};
\fill[cloop] (3.9944, 4.64) rectangle (6.3667, 4.96); \node[num, text=black!85] at (5.1806, 4.80) {7};
\fill[cfail] (6.3667, 4.64) rectangle (8.4000, 4.96); \node[num] at (7.3833, 4.80) {6};
\fill[cloop] (2.3000, 4.10) rectangle (8.0611, 4.42); \node[num, text=black!85] at (5.1806, 4.26) {17};
\fill[cfail] (8.0611, 4.10) rectangle (8.4000, 4.42); \node[num] at (8.2306, 4.26) {1};
\fill[cslow] (2.3000, 3.56) rectangle (3.4861, 3.88); \node[num] at (2.8931, 3.72) {7};
\fill[cloop] (3.4861, 3.56) rectangle (4.3333, 3.88); \node[num, text=black!85] at (3.9097, 3.72) {5};
\fill[cmod]  (4.3333, 3.56) rectangle (5.0111, 3.88); \node[num] at (4.6722, 3.72) {4};
\fill[cfail] (5.0111, 3.56) rectangle (8.4000, 3.88); \node[num] at (6.7056, 3.72) {20};
\fill[cvalid] (2.3000, 3.02) rectangle (8.4000, 3.34); \node[num] at (5.3500, 3.18) {36};

\fill[cvalid] (0.25, 2.695) rectangle ++(0.24, 0.13); \node[leg, anchor=west] at (0.53, 2.76) {valid timeline};
\fill[cslow]  (2.75, 2.695) rectangle ++(0.24, 0.13); \node[leg, anchor=west] at (3.03, 2.76) {overhead above 10\%};
\fill[cloop]  (5.55, 2.695) rectangle ++(0.24, 0.13); \node[leg, anchor=west] at (5.83, 2.76) {incomplete events};
\fill[cmod]   (0.25, 2.465) rectangle ++(0.24, 0.13); \node[leg, anchor=west] at (0.53, 2.53) {kernel modified};
\fill[cfail]  (2.75, 2.465) rectangle ++(0.24, 0.13); \node[leg, anchor=west] at (3.03, 2.53) {other errors};

\draw[card=violet] (0.00, 0.00) rectangle (8.60, 2.26);
\path[fill=violet!70!black, rounded corners=2.2pt] (0.02, 1.94) rectangle (8.58, 2.24);
\fill[violet!70!black] (0.02, 1.94) rectangle (8.58, 2.07);
\node[ttl] at (4.30, 2.09) {(b) Cost of recording};

\node[leg] at (3.960, 1.78) {CUDA GEMM};
\node[leg] at (7.030, 1.78) {Triton GEMM};
\node[labb] at (3.23, 1.53) {IKP};
\node[labb] at (4.69, 1.53) {ours};
\node[labb] at (6.30, 1.53) {KPerfIR};
\node[labb] at (7.76, 1.53) {ours};
\draw[black!40, line width=0.5pt] (0.12, 1.38) -- (8.48, 1.38);
\draw[black!40, line width=0.5pt] (5.495, 0.12) -- (5.495, 1.88);
\foreach \y in {0.94, 0.52} { \draw[black!18, line width=0.4pt] (0.12, \y) -- (8.48, \y); }
\node[labb, anchor=west] at (0.15, 1.15) {registers added};
\fill[black!8]   (2.55, 1.00) rectangle (3.91, 1.30); \node[labb] at (3.23, 1.15) {+2};
\fill[black!8]   (4.01, 1.00) rectangle (5.37, 1.30); \node[labb] at (4.69, 1.15) {+2};
\fill[cold!55]   (5.62, 1.00) rectangle (6.98, 1.30); \node[labb] at (6.30, 1.15) {+27};
\fill[cvalid!30] (7.08, 1.00) rectangle (8.44, 1.30); \node[labb] at (7.76, 1.15) {+8};
\node[labb, anchor=west] at (0.15, 0.73) {spill / SMEM};
\fill[cold!55]   (2.55, 0.58) rectangle (3.91, 0.88); \node[labb] at (3.23, 0.73) {+24\,B};
\fill[cvalid!30] (4.01, 0.58) rectangle (5.37, 0.88); \node[labb] at (4.69, 0.73) {0\,B};
\fill[cold!55]   (5.62, 0.58) rectangle (6.98, 0.88); \node[labb] at (6.30, 0.73) {+4\,KB};
\fill[cvalid!30] (7.08, 0.58) rectangle (8.44, 0.88); \node[labb] at (7.76, 0.73) {0\,B};
\node[labb, anchor=west] at (0.15, 0.31) {run-time overhead};
\fill[cold!55]   (2.55, 0.16) rectangle (3.91, 0.46); \node[labb] at (3.23, 0.31) {+19.0\%};
\fill[cvalid!30] (4.01, 0.16) rectangle (5.37, 0.46); \node[labb] at (4.69, 0.31) {+12.5\%};
\fill[cold!55]   (5.62, 0.16) rectangle (6.98, 0.46); \node[labb] at (6.30, 0.31) {+12.4\%};
\fill[cvalid!30] (7.08, 0.16) rectangle (8.44, 0.46); \node[labb] at (7.76, 0.31) {+2.3\%};

\end{tikzpicture}
\caption{Empirical motivations on H20: (a)~outcome when a coding agent places the probes with an existing profiler, on its own, or with \sys; (b)~registers, spill or shared memory, and run-time overhead added by each profiler.}
\label{fig:motiv-3exp-rev}
\end{figure}

%% file: overview_fig_rev.tex
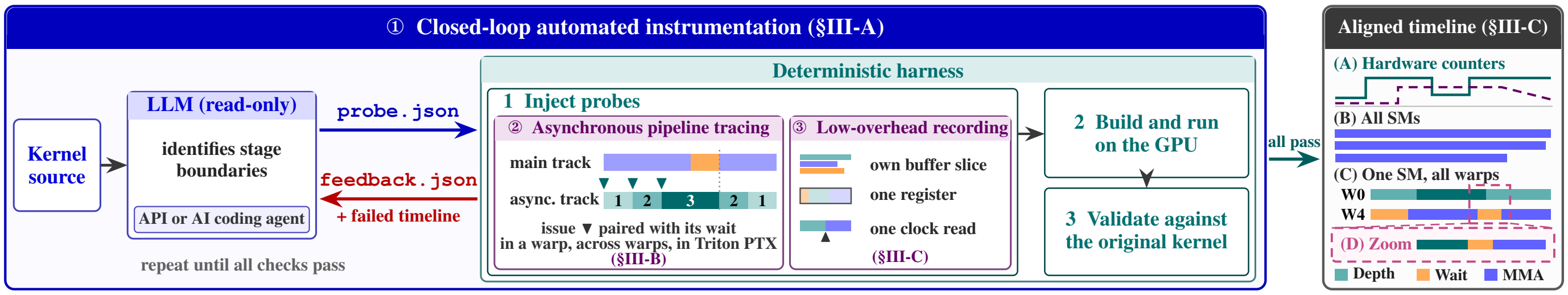
\begin{figure*}[t]
\centering
\resizebox{\textwidth}{!}{%
\begin{tikzpicture}[
  x=1cm, y=0.90cm,
  >=Stealth,
  font=\scriptsize\sffamily,
  card/.style={draw=#1!72!black, fill=#1!2, rounded corners=3pt, line width=0.82pt},
  subbox/.style={draw=#1!48!gray, fill=white, rounded corners=2pt, line width=0.58pt},
  itembox/.style={draw=#1!55!black, fill=white, rounded corners=1.5pt, line width=0.48pt},
  chip/.style={draw=#1!45!gray, fill=#1!6, rounded corners=1.2pt, line width=0.40pt},
  arr/.style={->, line width=0.92pt, draw=black!78},
  transfer/.style={->, line width=1.05pt, draw=#1, text=#1},
  filename/.style={inner sep=0pt, font=\fontsize{6.8}{7.5}\selectfont\ttfamily\bfseries},
  qualifier/.style={inner sep=0pt, font=\fontsize{6.0}{6.6}\selectfont\bfseries},
  ttl/.style={font=\fontsize{7.6}{8.4}\selectfont\bfseries, text=white},
  hd/.style={font=\fontsize{6.9}{7.6}\selectfont\bfseries},
  shd/.style={font=\fontsize{6.1}{6.8}\selectfont\bfseries},
  body/.style={font=\fontsize{6.4}{7.2}\selectfont\bfseries, text=black!86, align=center},
  small/.style={font=\fontsize{5.8}{6.4}\selectfont\bfseries, text=black!84},
  note/.style={font=\fontsize{5.6}{6.2}\selectfont\bfseries, text=black!80},
  ld/.style={fill=teal!62, draw=none},
  ldhi/.style={fill=teal!86!black, draw=none},
  wt/.style={fill=orange!65, draw=none},
  mm/.style={fill=blue!62, draw=none}
]

\draw[card=blue] (0.00, 0.00) rectangle (14.84, 3.70);
\path[fill=blue!74!black, rounded corners=2.6pt] (0.02, 3.14) rectangle (14.82, 3.68);
\fill[blue!74!black] (0.02, 3.14) rectangle (14.82, 3.32);
\node[ttl] at (7.42, 3.41)
  {\ding{172}\; Closed-loop automated instrumentation (\S\ref{sec:design-a})};

\draw[subbox=blue] (0.10, 1.02) rectangle (1.12, 2.22);
\node[hd, text=blue!85!black, align=center] at (0.61, 1.62) {Kernel\\source};
\draw[arr] (1.12, 1.62) -- (1.44, 1.62);

\draw[subbox=blue] (1.44, 0.66) rectangle (3.66, 2.58);
\fill[blue!14] (1.45, 2.22) rectangle (3.65, 2.57);
\node[hd, text=blue!85!black] at (2.55, 2.39) {LLM (read-only)};
\node[body] at (2.55, 1.70) {identifies stage\\boundaries};
\draw[chip=blue] (1.52, 0.74) rectangle (3.58, 1.08);
\node[note] at (2.55, 0.91) {API or AI coding agent};

\draw[transfer=blue!74!black] (3.70, 2.08)
  -- node[filename, above=3pt] {probe.json} (5.56, 2.08);
\draw[transfer=red!72!black] (5.56, 1.18)
  -- node[filename, above=3pt] {feedback.json}
     node[qualifier, below=3pt] {+ failed timeline} (3.70, 1.18);
\node[qualifier, text=black!62] at (2.80, 0.30) {repeat until all checks pass};

\draw[subbox=teal] (5.60, 0.10) rectangle (14.72, 3.04);
\fill[teal!14] (5.61, 2.70) rectangle (14.71, 3.03);
\node[hd, text=teal!86!black] at (10.16, 2.86) {Deterministic harness};

\draw[itembox=teal] (5.68, 0.18) rectangle (11.92, 2.62);
\node[hd, anchor=west, text=teal!88!black] at (5.74, 2.44) {1\; Inject probes};

\draw[subbox=violet] (5.76, 0.26) rectangle (9.16, 2.26);
\fill[violet!12] (5.77, 1.94) rectangle (9.15, 2.25);
\node[shd, text=violet!80!black] at (7.46, 2.095) {\ding{173}\; Asynchronous pipeline tracing};

\node[small, anchor=west] at (5.82, 1.66) {main track};
\fill[blue!38] (7.05, 1.55) rectangle (8.07, 1.77);
\fill[wt]      (8.07, 1.55) rectangle (8.41, 1.77);
\fill[blue!38] (8.41, 1.55) rectangle (9.08, 1.77);
\node[small, anchor=west] at (5.82, 1.16) {async.\ track};
\foreach \x in {7.05, 7.39, 7.73} {
  \node[inner sep=0pt, font=\fontsize{6.0}{6.6}\selectfont, text=teal!80!black] at (\x, 1.38) {$\blacktriangledown$};
}
\fill[teal!30] (7.05, 1.05) rectangle (7.39, 1.27);
\fill[teal!55] (7.39, 1.05) rectangle (7.73, 1.27);
\fill[teal!82!black] (7.73, 1.05) rectangle (8.41, 1.27);
\fill[teal!55] (8.41, 1.05) rectangle (8.75, 1.27);
\fill[teal!30] (8.75, 1.05) rectangle (9.08, 1.27);
\foreach \x/\d/\c in {7.22/1/black, 7.56/2/black, 8.07/3/white, 8.58/2/black, 8.915/1/black} {
  \node[inner sep=0pt, font=\fontsize{5.5}{6.1}\selectfont\bfseries, text=\c] at (\x, 1.16) {\d};
}
\draw[black!45, densely dotted, line width=0.5pt] (8.41, 1.82) -- (8.41, 1.00);
\node[note] at (7.46, 0.78) {issue $\blacktriangledown$ paired with its wait};
\node[note] at (7.46, 0.58) {in a warp, across warps, in Triton PTX};
\node[note, text=violet!80!black] at (7.46, 0.38) {(\S\ref{sec:design-b})};

\draw[subbox=violet] (9.24, 0.26) rectangle (11.84, 2.26);
\fill[violet!12] (9.25, 1.94) rectangle (11.83, 2.25);
\node[shd, text=violet!80!black] at (10.54, 2.095) {\ding{174}\; Low-overhead recording};
\fill[teal!55]   (9.36, 1.69) rectangle (9.96, 1.76);
\fill[blue!50]   (9.36, 1.60) rectangle (9.80, 1.67);
\fill[orange!70] (9.36, 1.51) rectangle (9.88, 1.58);
\node[small, anchor=west] at (10.06, 1.63) {own buffer slice};
\fill[orange!35] (9.36, 1.12) rectangle (9.46, 1.32);
\fill[teal!22]   (9.46, 1.12) rectangle (9.70, 1.32);
\fill[blue!16]   (9.70, 1.12) rectangle (9.96, 1.32);
\draw[draw=black!70, line width=0.45pt] (9.36, 1.12) rectangle (9.96, 1.32);
\node[small, anchor=west] at (10.06, 1.22) {one register};
\fill[teal!55] (9.36, 0.76) rectangle (9.66, 0.90);
\fill[blue!50] (9.66, 0.76) rectangle (9.96, 0.90);
\node[inner sep=0pt, font=\fontsize{5.4}{6.0}\selectfont, text=black!80] at (9.66, 0.68) {$\blacktriangle$};
\node[small, anchor=west] at (10.06, 0.80) {one clock read};
\node[note, text=violet!80!black] at (10.54, 0.41) {(\S\ref{sec:design-c})};

\draw[arr, line width=0.8pt] (11.92, 2.03) -- (12.24, 2.03);
\draw[itembox=teal] (12.24, 1.46) rectangle (14.64, 2.62);
\node[hd, text=teal!88!black, align=center] at (13.44, 2.04) {2\; Build and run\\on the GPU};

\draw[arr, line width=0.8pt] (13.44, 1.46) -- (13.44, 1.32);
\draw[itembox=teal] (12.24, 0.18) rectangle (14.64, 1.32);
\node[hd, text=teal!88!black, align=center] at (13.44, 0.75) {3\; Validate against\\the original kernel};

\draw[transfer=teal!72!black] (14.88, 1.70)
  -- node[above=2.5pt, inner sep=0pt, font=\fontsize{5.6}{6.2}\selectfont\bfseries] {all pass} (15.48, 1.70);

\draw[card=gray, draw=black!65] (15.52, 0.00) rectangle (18.34, 3.70);
\path[fill=black!78, rounded corners=2.6pt] (15.54, 3.14) rectangle (18.32, 3.68);
\fill[black!78] (15.54, 3.14) rectangle (18.32, 3.32);
\node[ttl, font=\fontsize{6.6}{7.4}\selectfont\bfseries] at (16.93, 3.41) {Aligned timeline (\S\ref{sec:impl-final})};

\node[anchor=west, small, text=teal!80!black, inner sep=1pt] at (15.60, 2.94) {(A) Hardware counters};
\draw[teal!78!black, line width=0.85pt] (15.66, 2.50) -- (16.02, 2.50) -- (16.02, 2.76) -- (16.80, 2.76) -- (16.80, 2.54) -- (17.24, 2.54) -- (17.24, 2.76) -- (18.20, 2.76);
\draw[violet!75!black, densely dashed, line width=0.75pt] (15.66, 2.43) -- (16.40, 2.43) -- (16.40, 2.64) -- (17.62, 2.64) -- (18.20, 2.48);
\draw[gray!50] (15.66, 2.39) -- (18.22, 2.39);

\node[anchor=west, small, inner sep=1pt] at (15.60, 2.22) {(B) All SMs};
\foreach \y/\xend in {1.98/18.20, 1.82/18.14, 1.66/17.68} {
  \fill[mm] (15.66, \y) rectangle (\xend, \y+0.11);
}

\node[anchor=west, small, inner sep=1pt] at (15.60, 1.48) {(C) One SM, all warps};
\node[anchor=east, inner sep=0pt, font=\fontsize{5.4}{6.0}\selectfont\bfseries] at (16.02, 1.24) {W0};
\fill[ld]   (16.08, 1.17) rectangle (16.62, 1.31);
\fill[ldhi] (16.62, 1.17) rectangle (17.44, 1.31);
\fill[ld]   (17.44, 1.17) rectangle (18.20, 1.31);
\node[anchor=east, inner sep=0pt, font=\fontsize{5.4}{6.0}\selectfont\bfseries] at (16.02, 0.98) {W4};
\fill[wt]   (16.08, 0.91) rectangle (16.52, 1.05);
\fill[mm]   (16.52, 0.91) rectangle (17.34, 1.05);
\fill[wt]   (17.34, 0.91) rectangle (17.62, 1.05);
\fill[mm]   (17.62, 0.91) rectangle (18.20, 1.05);
\draw[draw=magenta!78!black, densely dashed, line width=0.72pt] (17.24, 0.86) rectangle (17.72, 1.36);
\draw[draw=magenta!78!black, densely dashed, line width=0.5pt] (17.24, 0.86) -- (15.62, 0.80);
\draw[draw=magenta!78!black, densely dashed, line width=0.5pt] (17.72, 0.86) -- (18.24, 0.80);

\draw[draw=magenta!78!black, densely dashed, fill=magenta!4, rounded corners=1.5pt, line width=0.72pt]
  (15.62, 0.36) rectangle (18.24, 0.80);
\node[anchor=west, small, text=magenta!78!black, inner sep=1pt] at (15.68, 0.58) {(D) Zoom};
\fill[ldhi] (16.62, 0.52) rectangle (17.22, 0.64);
\fill[wt]   (17.22, 0.52) rectangle (17.52, 0.64);
\fill[mm]   (17.52, 0.52) rectangle (18.14, 0.64);

\foreach \x/\s/\t in {15.66/ld/Depth, 16.62/wt/Wait, 17.42/mm/MMA} {
  \fill[\s] (\x, 0.11) rectangle ++(0.15, 0.15);
  \node[anchor=west, font=\fontsize{5.4}{6.0}\selectfont\bfseries, text=black!88, inner sep=1pt] at (\x+0.17, 0.19) {\t};
}

\end{tikzpicture}%
}
\caption{\textcolor{revblue}{Overview of \sys. \ding{172}~The LLM specifies the stages, and a deterministic harness injects, runs, and validates the probes. The injected probes \ding{173}~trace asynchronous pipelines and \ding{174}~record at low overhead.}}
\label{fig:overview-rev}
\end{figure*}

%% file: fig_agent_loop_2p.tex
\providecommand{\draftnote}[1]{{\color{green!40!black}[#1]}}
\begin{figure}[t]
\centering
\definecolor{agG}{RGB}{37,125,224}
\definecolor{agU}{RGB}{214,96,30}
\begin{tikzpicture}[font=\scriptsize, line cap=round, line join=round]
\begin{scope}[x={(0.0227cm,0)}, y={(0,0.00556cm)}]
  \foreach \v/\l in {0/1000,200/1200,400/1400} { \draw[gray!35] (0,\v) -- (150,\v); \node[left, inner sep=1.5pt] at (0,\v) {\l}; }
  \foreach \t in {0,50,100,150} { \draw (\t,0) -- (\t,-8); \node[below, inner sep=2pt] at (\t,-8) {\t}; }
  \draw (0,0) -- (150,0); \draw (0,0) -- (0,450);
  \node[below] at (75,-52) {working time (min)};
  \node[rotate=90] at (-36,225) {kernel time ($\mu$s)};
  \draw[agU, thick, densely dashed] (0,396.9) -- (79.7,396.9) -- (79.7,287.7) -- (97.1,287.7) -- (97.1,244.6) -- (150,244.6);
  \foreach \p in {(79.7,287.7),(97.1,244.6)} { \fill[agU] \p circle (1.3pt); }
  \draw[agG, thick] (0,394.4) -- (8.1,394.4) -- (8.1,124.8) -- (41.3,124.8) -- (41.3,84.3) -- (58,84.3) -- (58,57.8) -- (76.1,57.8) -- (76.1,42.6) -- (150,42.6);
  \foreach \p in {(8.1,124.8),(41.3,84.3),(58,57.8),(76.1,42.6)} { \fill[agG] \p circle (1.3pt); }
  \node[agG!70!black, anchor=south east, inner sep=1.5pt] at (150,46) {guided: 1,043};
  \node[agU!80!black, anchor=north east, inner sep=1.5pt] at (150,238) {unguided: 1,245};
  \node[anchor=north west, inner sep=1pt] at (2,448) {(a)};
\end{scope}
\begin{scope}[xshift=4.35cm, x={(0.189cm,0)}, y={(0,0.00556cm)}]
  \foreach \v in {0,200,400} { \draw[gray!35] (0,\v) -- (18,\v); }
  \foreach \t in {0,6,12,18} { \draw (\t,0) -- (\t,-8); \node[below, inner sep=2pt] at (\t,-8) {\t}; }
  \draw (0,0) -- (18,0); \draw (0,0) -- (0,450);
  \node[below] at (9,-52) {tokens (millions)};
  \draw[agU, thick, densely dashed] (0,396.9) -- (10.01,396.9) -- (10.01,287.7) -- (14.46,287.7) -- (14.46,244.6) -- (17.11,244.6);
  \foreach \p in {(10.01,287.7),(14.46,244.6)} { \fill[agU] \p circle (1.3pt); }
  \draw[agG, thick] (0,394.4) -- (0.18,394.4) -- (0.18,124.8) -- (4.00,124.8) -- (4.00,84.3) -- (7.08,84.3) -- (7.08,57.8) -- (12.10,57.8) -- (12.10,42.6) -- (17.77,42.6);
  \foreach \p in {(0.18,124.8),(4.00,84.3),(7.08,57.8),(12.10,42.6)} { \fill[agG] \p circle (1.3pt); }
  \node[anchor=north west, inner sep=1pt] at (0.3,448) {(b)};
\end{scope}
\end{tikzpicture}
\caption{Qwen Code with Qwen4-Max optimizing a tensor-parallel step, an all-to-all exchange followed by a GEMM, on two MI308X GPUs. The solid line is the agent guided by \sys's idle-time table, and the dashed line is the same agent given run times only. Both panels show the time of the fastest accepted version, (a)~against working time and (b)~against tokens spent; each dot is an accepted change. One run per setting.}
\label{fig:agent-loop}
\end{figure}
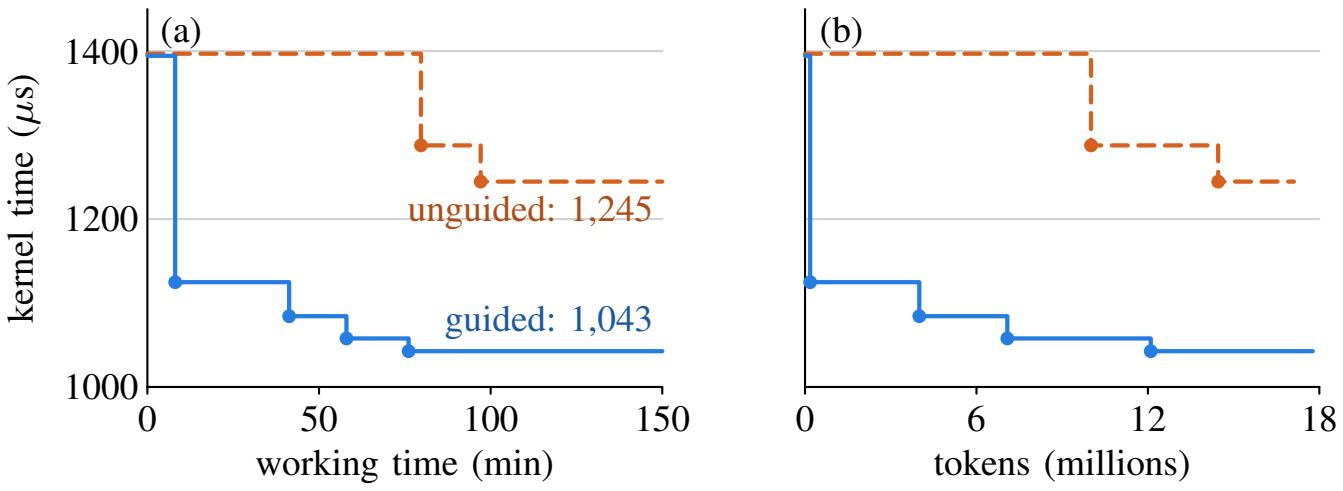